# PosterSentry: A Lightweight Multimodal Classifier for Detecting Scientific Posters in Open Repositories

**Authors**
Jamey O'Neill[1], Dorian Portillo[1], Nahid Zeinali[1], Sanjay Soundarajan[1], Gerard Blake[2], Parth Sarin[3], Adam Buttrick[4], Bhavesh Patel[1,*]

**Affiliations**
[1] FAIR Data Innovations Hub, California Medical Innovations Institute, San Diego, CA, USA
[2] The University of Chicago, Chicago, IL, USA
[3] Stanford University, Palo Alto, CA, USA
[4] DataCite, International Data Citation Initiative e.V., Hannover, Germany

***Corresponding author**:
Bhavesh Patel
Research Professor
FAIR Data Innovations Hub
California Medical Innovations Institute
11107 Roselle St.
San Diego, CA 92121
Email: bpatel@calmi2.org

# Abstract

Open repositories host thousands of records that depositors label as posters, but many are abstracts, papers, or other documents. This degrades pipelines that treat them as posters. We encountered this problem while building Posters.science, the largest registry of FAIR (Findable, Accessible, Interoperable, and Reusable) scientific posters. To address it, we developed PosterSentry, an open-source multimodal classifier that identifies whether a PDF is a genuine scientific poster. It combines a static text embedding with 15 visual and 15 structural features. Logistic regression then classifies each file in under a second on a CPU. Three reviewers independently labeled 3,414 candidate documents. After blinded adjudication of disagreements, the reference set contained 1,623 posters and 1,791 other documents. PosterSentry agrees with the reference labels on 94.4% of held-out documents. Applied to 30,139 PDFs labeled as posters on Zenodo and Figshare, it classified 80.4% as posters, suggesting that roughly one in five records may be mislabeled. PosterSentry offers a practical tool for auditing poster metadata at scale.

# Introduction

Scientific posters are among the most common ways of scientific communication, with millions presented at conferences each year[1,2]. They hold rich, often early-stage findings that could be valuable resources if made broadly available. Yet, posters are rarely shared or reused after the conference ends. Our study found only 150,000 posters shared online over the past decades, when several million were likely presented over that period[3]. Even when shared, they lack persistent identifiers and rich metadata, making them hard to find, reuse, and cite. For instance, an analysis of posters deposited on Figshare[4] and Zenodo[5], two of the largest repositories where posters are shared, found citations for only about one percent of them[6].

We are addressing this gap in the Posters.science project by simplifying the sharing of FAIR (Findable, Accessible, Interoperable, Reusable) posters and developing the largest open registry of scientific posters. It particularly creates FAIR poster records by extracting machine-actionable metadata from poster PDFs deposited in open-access, generalist repositories[7]. Building that index surfaced a quality problem. The label “poster” on a record is assigned by the depositor, and it is not always reliable. As we were harvesting thousands of records labeled as posters on Zenodo and Figshare, we found that many were not true posters. Instead, we discovered some multi-page research papers, conference programs, flyers, abstract books, and presentation slides. This mislabeling broke our downstream processing. Our metadata extractor, built for the single-page, multi-panel layout of a poster, produces unreliable output when handed a multi-page document. Manual curation at the scale of tens of thousands of records was not practical.

This unreliability is neither specific to posters nor unique to our pipeline. Depositor-supplied metadata in open repositories is a well-documented weak point: the resource-type field in particular is defined and applied inconsistently from one repository to the next[8], and document-type misclassification is measurable even in professionally curated bibliographic databases[9]. Because deposits accumulate far faster than any team can inspect them, manual review does not scale, and automated quality assessment has long been the proposed alternative for large repositories[10]. What remains unmet is a reliable automated way to verify the document type of a record before downstream tools rely on it.

Document classification research has mostly separated broad genres; the RVL-CDIP benchmark, for example, distinguishes categories such as letters, invoices, and scientific publications[11]. Repository quality control has focused on the completeness of deposited metadata rather than on the document behind the record. Our problem sits between the two: the type label exists, but it is frequently wrong, and checking it requires reading each document. To our knowledge, no tool currently exists to identify scientific posters.

To address this challenge at large scale, we developed PosterSentry, an open-source, lightweight multimodal classifier that identifies whether a PDF is a genuine scientific poster. It combines a static text embedding with visual and structural features and classifies the result with logistic regression. This tool is not only necessary for Posters.science, but also critical for larger efforts like COMET (Collaborative Metadata) that aim to improve the accuracy and completeness of metadata for all scientific records[12]. We present here the details about the development and validation of PosterSentry along with results from applying it to identify true poster records on Zenodo and Figshare.

# Methods

## Overall architecture

PosterSentry follows a deliberately shallow pipeline: it extracts a fixed set of features from each PDF and classifies them with two small logistic regressions (Figure 1). A stage-one logistic regression summarizes a 512-dimensional static text embedding into a single text score. The final classifier then decides poster or non-poster from 542 features: the text embedding (summarized as the text score) together with 15 visual features from the rendered page image and 15 structural features from PDF layout analysis.

We chose engineered features with a linear classifier over an end-to-end deep model for three reasons. The boundary between posters and other documents is well separated by strong priors: page geometry, visual density, and first-page text. A linear model captures it without the data and compute a deep network would require. Logistic regression is also interpretable: each coefficient states directly how a feature moves the decision, which matters for a screening gate that people must trust and audit. And the design is cheap and portable: the classifier runs in well under a second per file on a CPU with no deep-learning framework. The subsections below describe the features, the model, the training and validation dataset, and the training and validation processes.

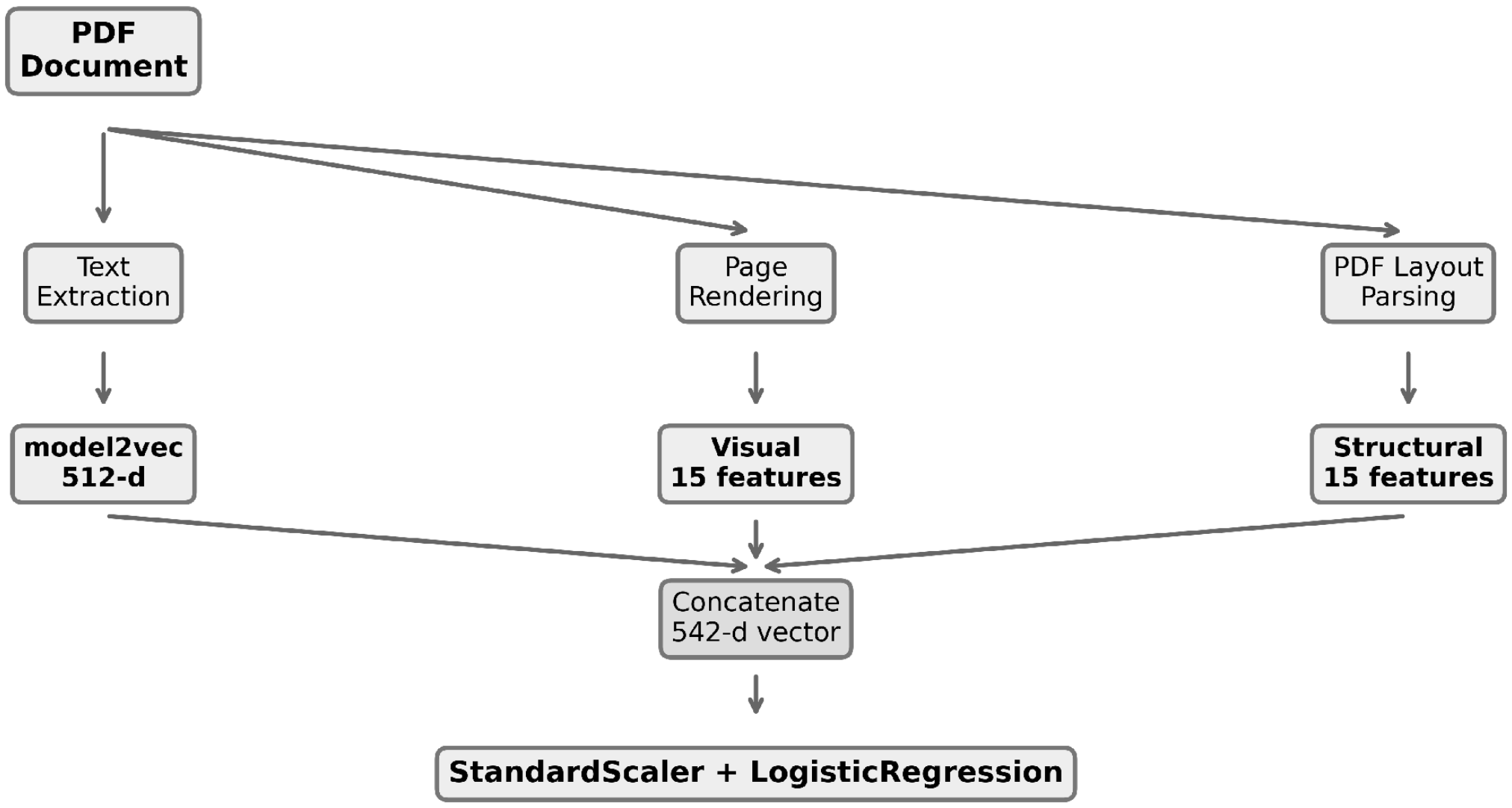

***Figure 1**. PosterSentry architecture. Text, visual, and structural features are extracted independently; a stage-one logistic regression summarizes the text embedding into a single text score, and the final classifier decides from the 542-feature vector of the text score and the visual and structural features.*

## Features

The text channel contributed 512 dimensions. First-page text is extracted with the layout engine of poster2json[13], which reads the page with pdfplumber[14] and rebuilds the reading order of multi-column layouts from the PDF content stream, falling back to pdfplumber's default extraction when it returns no text. The text is cleaned by whitespace normalization and truncation to 4,000 characters, and encoded with model2vec (minishlab/potion-base-32M)[15] into an L2-normalized 512-dimensional vector. The visual channel contributed 15 dimensions. The first page was rendered to an image with pypdfium2[16] at 72 dots per inch and resized to 256 by 256 pixels, from which we computed per-channel color statistics, local contrast, color diversity, edge density from gradient magnitude, spatial complexity from the high-frequency energy ratio of a fast Fourier transform, white space ratio, and high-contrast ratio. The structural channel contributed 15 dimensions from PDF layout analysis, including page count, page dimensions and aspect ratio, area in square inches, a landscape flag, text-block count, font count, average font size and its variance, a title score, text density, line count, file size, and file size per page. The thirty visual and structural features are listed in Table 1.

***Table 1**. The 542 features of the final classifier: the stage-one text score followed by the thirty visual and structural features, of which the first fifteen come from the rendered first-page image and the second fifteen from PDF layout analysis. The third column gives each feature's standardized coefficient in the final classifier, where a positive value favors the poster class.*

| Feature | Definition | Coefficient |
| --- | --- | --- |
| text_score | Stage-one poster probability from the logistic regression over the 512-dimensional text embedding | +0.60 |
| img_width | Rendered-image width in pixels | +0.57 |
| img_height | Rendered-image height in pixels | +0.59 |
| img_aspect_ratio | Rendered-image width divided by height | -0.29 |
| mean_r | Mean of the red channel | -0.32 |
| mean_g | Mean of the green channel | +1.21 |
| mean_b | Mean of the blue channel | -0.13 |
| std_r | Standard deviation of the red channel | -0.32 |
| std_g | Standard deviation of the green channel | +0.30 |
| std_b | Standard deviation of the blue channel | -0.15 |
| local_contrast | Standard deviation of the grayscale image | +0.33 |
| color_diversity | Unique quantized colors in a 32 by 32 thumbnail, scaled | +0.73 |
| edge_density | Mean gradient magnitude, scaled | +0.78 |
| spatial_complexity | High-frequency share of FFT energy | -0.16 |
| white_space_ratio | Share of near-white pixels | -0.92 |
| high_contrast_ratio | Share of very dark plus very bright pixels | +0.01 |
| page_count | Number of pages in the PDF | -3.47 |
| page_width_pt | First-page width in points | +0.59 |
| page_height_pt | First-page height in points | +0.58 |
| page_aspect_ratio | First-page width divided by height | -0.20 |
| page_area_sqin | First-page area in square inches | -0.83 |
| is_landscape | 1 if page width exceeds height | +1.06 |
| text_block_count | Text blocks on the first page | +0.56 |
| font_count | Distinct fonts in the document | +0.58 |
| avg_font_size | Mean font size on the first page | -0.30 |
| font_size_variance | Variance of first-page font sizes | +0.36 |
| title_score | Largest font size divided by mean font size | -0.09 |
| text_density | Text area divided by page area | -0.17 |
| line_count | Text lines on the first page | +1.88 |
| file_size_kb | File size in kilobytes | -1.76 |
| size_per_page_kb | File size divided by page count | +2.61 |

## Model

We chose logistic regression for its interpretability, its speed, and its resistance to overfitting on a training set of this size[17]. The classifier is stacked in two stages. Stage one standardizes the 512-dimensional text embedding with a scikit-learn StandardScaler[18] and scores it with a logistic regression. The resulting poster probability is the text score. Stage two standardizes the 542-feature vector of the text score and the 30 visual and structural features and classifies it with a second logistic regression. Both stages use the same fixed recipe (LBFGS solver, inverse regularization strength of 1.0, balanced class weights, up to 1,000 iterations), which are scikit-learn defaults fixed in advance, and no hyperparameter search was performed.

## Training and validation dataset

To create our training and validation dataset, we started with 30,205 PDF documents harvested from Zenodo and Figshare with the poster-repo-scraper tool[19]. Records were collected through December 2025 by querying each repository's public API for records whose resource type was set to “poster” and downloading the associated PDF. A total of 66 files could not be read (empty, corrupt, or unprocessable downloads), leaving 30,139 usable documents (21,611 from Zenodo and 8,528 from Figshare). For labeling, training, and release, we retained only documents released under CC0 or CC-BY licenses, giving a total of 3,414 documents, whose titles, creators, DOIs, and licenses are listed in our Zenodo dataset[20]. For narrowing candidates in the human survey, we assumed most actual likely-posters to be single-page PDF files that were labeled as “poster” by their depositories. Candidate non-posters were extracted pages from multi-page documents deposited under the poster resource type. From these pools, we hypothesized a ~50:50 class-balanced candidate set.

Three members of our team labeled these 3,414 documents as posters or non-posters. To facilitate their labeling, we built a survey website. Each document was rendered to a single-page image, and the survey asked one question per image: whether it shows a poster, with the options poster, non-poster, and unsure. Documents without a unanimous panel went through final blinded adjudication. Arbitration by the researcher or another expert is one of the standard procedures for finalizing labels on contested items, alongside majority rule among added raters and consensus discussion, with the requirement that the chosen procedure be justified[21]. We chose a single blinded adjudicator rather than a consensus discussion because discussion among the raters would compromise the independence of the ratings on which the reliability analysis rests[22,23]. The adjudicator re-examined each document image in randomized order without access to the panel votes, including their own earlier ones, or to any model output, so the finalized labels could not simply echo the majority. To characterize what the panel and the model each found difficult, every panel-contested document and every out-of-fold model error was independently assigned one of ten different document types among the erroneously labeled posters and non-posters. The resulting typology is reported in the Results.

## Training process

PosterSentry was trained on these human-annotated labels. Of the 3,414 labeled documents, 7 PDFs had no extractable text, and 172 were near-duplicates (documents deposited more than once, detected by identical normalized text prefixes). Both were removed before splitting, leaving a naturally balanced corpus of 3,235 documents: 1,605 posters and 1,630 other documents. We used a stratified 85/15 train and test split at a fixed random seed (42), leaving 486 documents held out. For error analysis, we additionally computed nested out-of-fold predictions with five-fold cross-validation, refitting the entire two-stage recipe within each fold, so every document receives a prediction from a pipeline that never saw its label. Both stages and both scalers were fit on the training split only; stage two is trained on inner five-fold out-of-fold text scores, so it never sees a text score produced by a stage-one model that was fit on the same document. The trained model is stored as a NumPy archive containing both stages' logistic regression weights and biases, both scalers' parameters, and the label mapping. The head is about 20 KB.

## Validation Process

PosterSentry makes a binary decision, poster versus non-poster, and we evaluated it against the human-validated labels. Agreement among raters is quantified with Krippendorff's alpha for nominal data[21] (Eq. 1).

$$\alpha = 1 - \frac{D_o}{D_e} \quad \text{(Eq. 1)}$$

Here, $D_o$ is the observed disagreement in the coincidence matrix and $D_e$ the disagreement expected by chance. The coincidence-matrix form tolerates the variable number of usable ratings per poster, and unsure is treated as a distinct category (we also report alpha with unsure set aside). Each alpha carried a 95% percentile bootstrap interval from 2,000 resamples of the documents[24]. We computed alpha among the three panel reviewers, and again with PosterSentry added as a fourth rater. An unchanged value means the model’s labels fit the panel’s pattern of agreement, but it does not show that the model could replace a reviewer, nor that its errors are balanced between the classes. Reliability coefficients describe interchangeable human coders, whereas an automated classifier is conventionally validated as an instrument against human labels[25], so we report the model’s agreement with the human-validated labels and test separately whether it could stand in for a reviewer. Agreement was reported for each reviewer against the consensus and for the model against the final human-validated labels, each as a proportion $\hat{p} = \frac{k}{n}$ with a 95% Wilson score interval over the documents each rater judged (Eq. 2).

$$CI_{95} = \frac{\hat{p} + \frac{z^2}{2n} \pm z\sqrt{\frac{\hat{p}(1-\hat{p})}{n} + \frac{z^2}{4n^2}}}{1 + \frac{z^2}{n}}, z = 1.96 \quad \text{(Eq. 2)}$$

Because a reviewer's own vote is part of the plain consensus, we also scored each reviewer against a leave-one-out consensus, the majority of the other two votes on the document, excluding for that reviewer the documents where the other two disagreed. We summarized the calibration of the model's poster score with the out-of-fold Brier score and a ten-bin expected calibration error. The conventional reading of alpha is that values roughly at or above 0.80 indicate good reliability, and 0.667 is the minimum for tentative conclusions[22,26]. All resampling used a fixed random seed, and the accompanying notebook regenerates every value reported below from the released survey votes, adjudication decisions, and features[20]. Reliability and label finalization are kept separate: the alpha we report always comes from the original independent ratings, because resolving disagreements afterward cannot legitimately raise a reliability coefficient[22,23].

To test whether the model could stand in for a reviewer, we used the alternative annotator test[27]. The test holds out one reviewer at a time and asks, document by document, whether the model agrees with the remaining two reviewers at least as often as the held-out reviewer does. The share of documents on which the model does at least as well is its advantage probability, and a one-sided paired t-test checks whether it trails the held-out reviewer's by less than a margin, epsilon, set by how much cheaper the model is than a person. With the Benjamini-Yekutieli correction across reviewers, the model passes if it wins against at least half of them. The authors suggest an epsilon of 0.2 for expert annotators, and we report results down to 0.05. Because the model was trained on labels that the held-out reviewer helped make, we repeated the test with models retrained under the identical recipe only on the documents where the other two reviewers agreed, rotating the held-out reviewer. Finally, we compared the model's out-of-fold poster score with the raw vote pattern on each document, from three poster votes to none. Unsure votes were set aside in the test, and documents with an unsure vote were left out of the vote-pattern comparison.

# Results

## Internal held-out performance on the human-validated labels

On the 486 held-out documents, PosterSentry agreed with the human-validated labels on 94.4% (95% CI 92.0 to 96.2), with near-symmetric performance on the two classes (Table 2). Nested out-of-fold cross-validation over the full corpus gave 94.4%. The error analysis below uses these out-of-fold predictions, so no document was ever scored by a model that saw its label. In plain terms, the model gives the same answer as the human reviewers for about 94 of every 100 documents it has never seen.

*Table 2. Held-out performance on the human-validated labels. The test split holds 486 of the 3,235 deduplicated documents, with balanced classes.*

| Class | Precision | Recall | F1 |
| --- | --- | --- | --- |
| non-poster | 0.936 | 0.955 | 0.945 |
| poster | 0.953 | 0.934 | 0.943 |

## Feature importance

The standardized coefficients of the final classifier identify the features that drive the decision, and every one of them is a named quantity (Figure 2, Table 1). The strongest signal, as expected, is page count, pushing away from poster as pages accumulate, followed by file size per page and line count pushing toward poster: the profile of a dense single-page sheet. Page width, rendered-image width, edge density, the landscape flag, and color diversity follow, with total file size pushing away. The text score, the entire text channel summarized in one feature, carries a moderate positive weight and ranks eleventh of the 542. The ablations in the next paragraph show that it adds a small gain on top of the engineered features. In plain terms, the model recognizes a poster mostly by its shape and density: one wide page, packed with lines of text.

Because the corpus construction ties page count to the labels, with candidate posters drawn single-page and the non-poster pool skewed multi-page, we checked whether the model leans on the feature. Retrained without page count under the identical recipe, the model scored almost the same (93.8% held out and 94.2% out of fold, against 94.4% and 94.4%), and page count alone was a weak classifier (82.9% held out) that carries almost no signal among multi-page documents. A stronger test removed, jointly, all eleven geometry and size features the candidate pre-screen could leak through: page count, the page dimension, aspect ratio, landscape, and area features, the file size features, and the rendered image dimensions. Agreement fell only modestly (90.5% held out, 92.3% out of fold), while accuracy on the two strata where geometry could shortcut the decision, single-page non-posters and multi-page posters, rose from 59.4% and 63.2% to 67.3% and 69.9%. The stacking itself is load-bearing: on the identical features and recipe, the raw 542-dimensional concatenation reached only 89.2% outof fold, against 94.2% for the 30 engineered features alone and 94.4% for the stacked model. In short, the model does not simply count pages: it still separates posters from other documents when every page-geometry cue is removed.

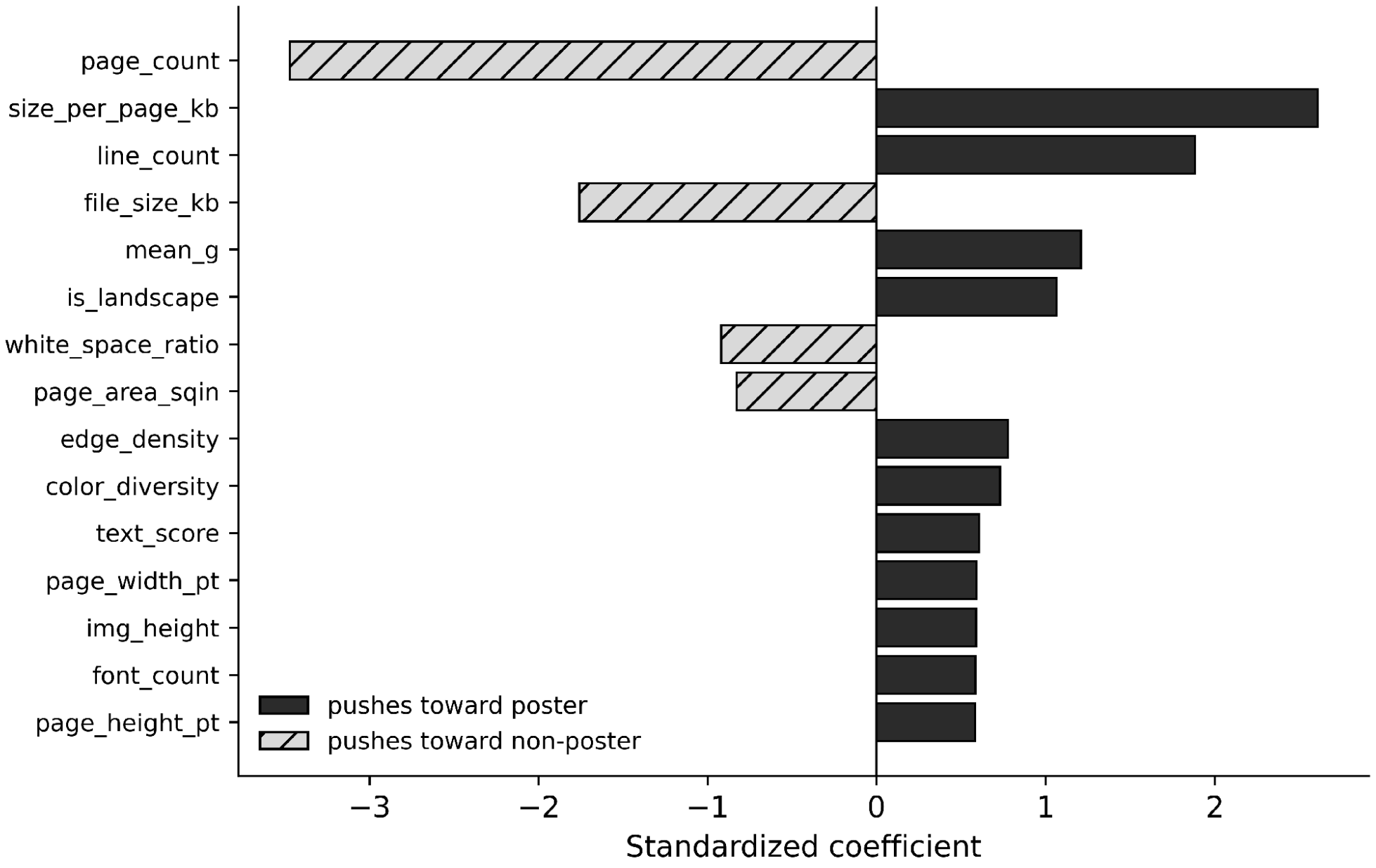

*Figure 2. The fifteen features of the final classifier with the largest absolute standardized coefficients (all 542 appear in Table 1). Bars to the right push toward the poster class, bars to the left toward non-poster.*

## Human inter-rater reliability

The three panel reviewers agreed at a Krippendorff's alpha of 0.793 (95% CI 0.777 to 0.808), at the threshold of the conventional 0.80 level for good reliability, and setting unsure aside raised it to 0.832. The bootstrap distribution of alpha[29] puts the probability that true reliability falls below the 0.667 threshold for tentative conclusions under 0.001. Of the 3,414 documents, 58 produced an exact split, and unsure accounted for 1.5% of all votes. Put simply, the three reviewers agreed with one another well enough to support firm conclusions, and they rarely needed the unsure option.

The blinded adjudication upheld the two-to-one majority on 264 of the 362 split documents (73%) and settled the 58 exact ties 41 to 17 in favor of poster (adjudication.csv in our Zenodo dataset[20]. The adjudicated decision matched the adjudicator's own earlier panel vote on 75% of the split documents and 76% of the ties. Across all 3,414 documents, the final labels were 1,623 posters and 1,791 other documents, so every document in the study carries a human-validated label.

## Agreement between the model and the panel

Treated as a fourth rater through its out-of-fold labels, PosterSentry agreed with the final human-validated labels on 94.4% of documents. Adding it to the three-reviewer panel left the panel's inter-rater alpha essentially unchanged (0.793 to 0.798; Figure 3): the model’s labels fit the panel’s pattern of agreement..

Scoring a reviewer against the plain consensus flatters the reviewer, because their own vote is part of the majority being matched, so Table 3 also scores each reviewer against the majority of the other two votes (leave-one-out). On that footing the reviewers spanned 93.2% to 97.6%, and the model, at 94.4%, sat within that span, above the leave-one-out consistency of two of the three reviewers (Table 3). In other words, the model agrees with the human labels about as often as the reviewers agree with one another.

***Table 3**. Reviewer agreement with the panel consensus, plain and leave-one-out, with 95% Wilson intervals; the model row reports out-of-fold agreement with the final human-validated labels. The leave-one-out column excludes, for each reviewer, the documents where the other two reviewers disagree.*

| Rater | Agreement (95% CI) | Leave-one-out (95% CI) |
| --- | --- | --- |
| Reviewer 1 | 98.2% (97.7 to 98.6) | 97.6% (97.0 to 98.1) |
| Reviewer 2 | 96.0% (95.3 to 96.6) | 94.0% (93.1 to 94.8) |
| Reviewer 3 | 94.9% (94.1 to 95.6) | 93.2% (92.3 to 94.1) |
| PosterSentry (out-of-fold) | 94.4% (93.6 to 95.1) | 94.4% (93.6 to 95.1) |

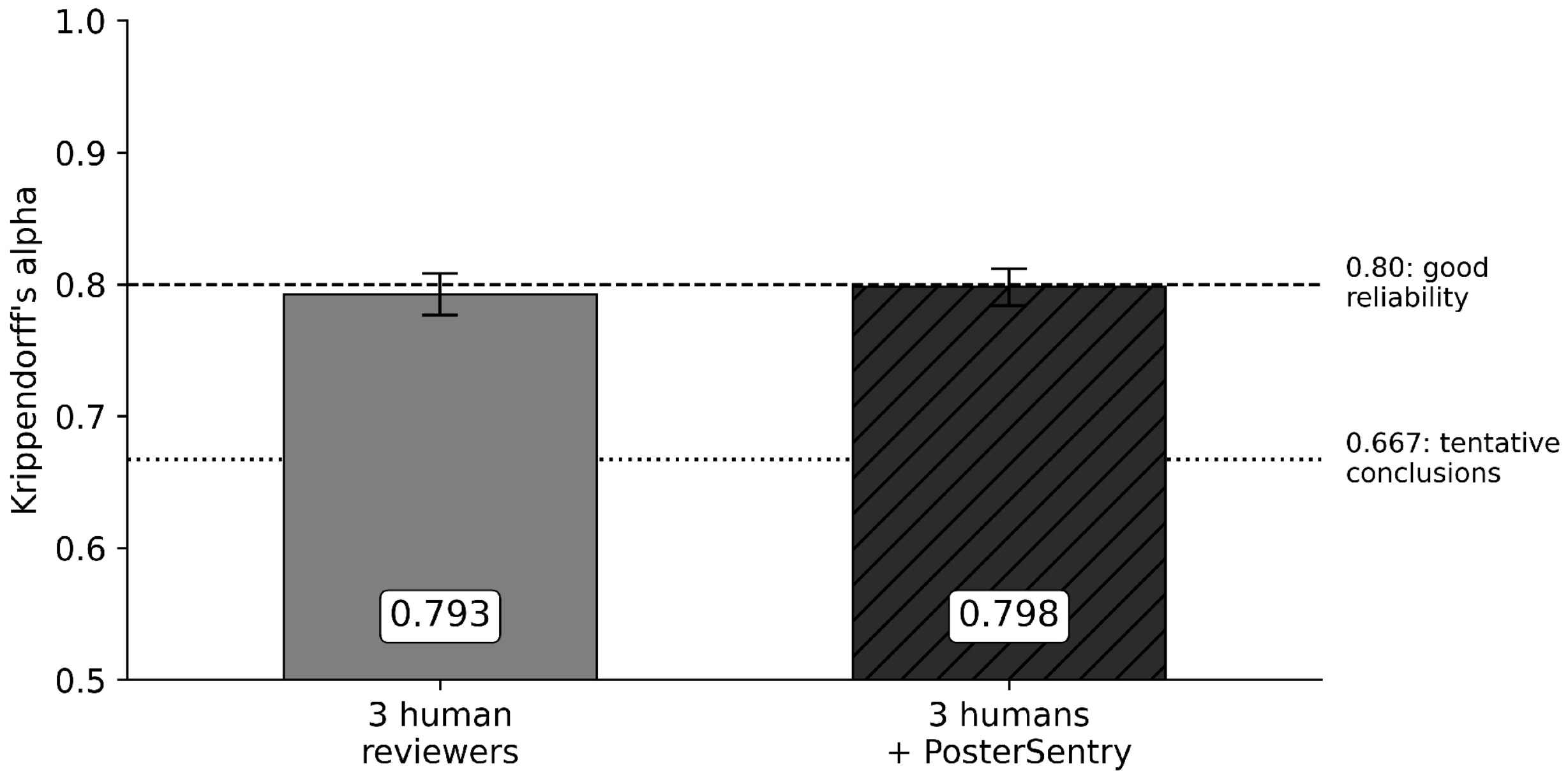

***Figure 3**. Krippendorff's alpha for the three-reviewer panel and for the same panel with PosterSentry added as a fourth rater. Error bars are 95% bootstrap intervals; the dashed and dotted lines mark the conventional 0.80 (good) and 0.667 (tentative) levels.*

The alternative annotator test makes this comparison formal. Holding out each reviewer in turn, the model agreed with the remaining two reviewers at least as often as the held-out reviewer did on 97% of documents, averaged over the three reviewers, and it passed the test against all three, both at the margin suggested for expert annotators (epsilon of 0.2) and at an epsilon of 0.05. The result held without any help from the held-out reviewer's labels: models retrained only on the documents where the other two reviewers agreed matched the held-out reviewer's votes on 93.2%, 91.5%, and 89.9% of documents, inside the range of the two human reviewers' agreement with that same reviewer (92.7% to 93.6%, 89.3% to 93.6%, and 89.3% to 92.7%). The test speaks to agreement rather than balance, and the model's errors lean slightly toward missed posters, as the next section shows.

## What the model and the reviewers disagree about

Out of fold, the model departed from the human-validated labels on 181 of the 3,235 documents (5.6%), skewed toward misses: 81 non-posters called posters and 100 posters missed (Table 4). The errors were hesitant rather than brash: only 28% carried a score at or beyond 0.9 or 0.1, while 52% opposed a panel that was unanimous. The model's mistakes, in short, are mostly uncertain calls on hard documents rather than confident blunders.

***Table 4**. Out-of-fold outcomes against the human-validated labels, by panel unanimity and score confidence. A document is panel-unanimous when every non-unsure vote is identical; the model is confident, by score threshold, at a poster score at or beyond 0.9 or 0.1.*

| Out-of-fold outcome | n | Panel-unanimous | Model-confident |
| --- | --- | --- | --- |
| Correct | 3,054 | 2,728 (89%) | 2,571 (84%) |
| Errors | 181 | 94 (52%) | 51 (28%) |
| Called poster, label non-poster | 81 | 42 (52%) | 26 (32%) |
| Called non-poster, label poster | 100 | 52 (52%) | 25 (25%) |

The document types behind these numbers were established by curating every contested document and every model error into a fixed document-type taxonomy from its rendered image (Table 5). The documents that divided the panel were mostly genuine conference posters at the edge of the genre (263 of 420), followed by flyers and infographics: people mostly disagreed about how far the poster genre stretches. The model's false posters were led by such edge-of-genre posters (31 of 81) and flyers (19), with slides, infographics, and paper pages behind, since the stage-one text score vetoes most text-bearing paper pages. Its missed posters were mostly true posters with unconventional layouts (71 of 100). People and the model, in other words, struggle with the same documents: those at the edge of what counts as a poster.

***Table 5**. Independent document-type labels for the panel-contested documents and the model's out-of-fold errors. Each document's type was curated from its rendered image; a 12% double-labeled sample agreed 94% of the time.*

| Document type | Panel-contested (n=420) | Model false posters (n=81) | Model missed posters (n=100) |
| --- | --- | --- | --- |
| conference poster | 263 | 31 | 71 |
| flyer | 53 | 19 | 9 |
| infographic | 39 | 8 | 10 |
| paper page | 15 | 6 | 2 |
| slides | 19 | 8 | 1 |
| abstract page | 12 | 0 | 2 |
| report cover | 9 | 1 | 3 |
| other | 8 | 5 | 1 |
| program | 2 | 3 | 1 |

Agreement tracked how decisively the panel voted (Figure 4, left): 96.7% on the 2,822 documents the panel rated unanimously, falling to 79.7% on the 355 documents decided two to one. The model's score followed the raw votes as well: its mean out-of-fold poster score was 0.94 on documents all three reviewers called posters, 0.80 where two did, 0.46 where one did, and 0.07 where none did. Where the reviewers found a document easy, so did the model. Its remaining errors concentrate on the same documents that divided the people who labeled them.

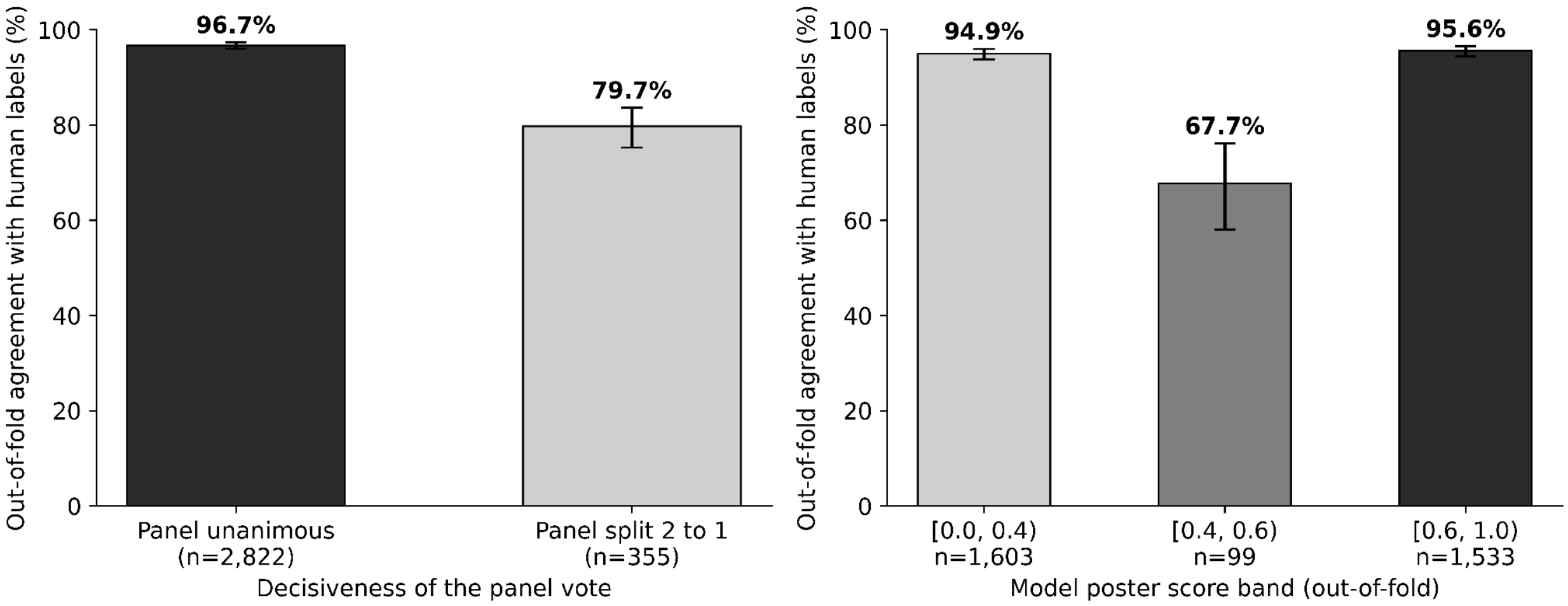

***Figure 4**. Out-of-fold agreement with the human-validated labels, stratified by the decisiveness of the panel vote (left) and by the band of the model's out-of-fold poster score (right). Error bars are 95% Wilson intervals.*

## Score bands and calibration

The score was informative at the extremes and honest about the middle (Figure 4, right). Documents scored below 0.4 or above 0.6 agreed with the human labels 94.9% and 95.6% of the time, while the 99 documents in the borderline band between 0.4 and 0.6 agreed only 67.7%. The score was also approximately calibrated, with an out-of-fold Brier score of 0.045 and an expected calibration error of 0.016. A high or low score can therefore be trusted, and a middling score is a signal to send the document to a person.

## Corpus-wide deployment

Applied to all 30,139 readable PDFs labeled as posters on Zenodo and Figshare, PosterSentry classified 24,222 (80.4%) as posters and 5,917 (19.6%) as other documents, with a similar picture in both repositories (78.5% of Zenodo records and 85.1% of Figshare records classified as posters). Correcting this share for the model's own measured error rates[28] gives 15.1% other documents; because error rates on the full corpus may differ from those on the labeled set (Limitations), we report the uncorrected share. The scores were strongly bimodal, and only 1,047 documents (3.5%) fell in the borderline band that is routed to a person.

## Discussion

PosterSentry agrees with people who built the labels. Three reviewers who each rated every document agreed well enough to support firm conclusions, and a blinded adjudication settled every document they contested, so the model was trained and judged against labels people can trust. Against that standard, PosterSentry agrees with the human labels on about 94 of every 100 documents it has not seen, within the range of the reviewers' own agreement with one another, and adding it to the panel leaves the panel's reliability unchanged and it passes a formal test for replacing a human annotator. By that standard, the model behaves like one more consistent reviewer.

The most consequential finding concerns the repositories themselves: roughly one in five records labeled as posters on Zenodo and Figshare is something else, such as a paper, a slide deck, a flyer, an abstract book, or a conference program, and the share stays large after correcting for the model's own errors. The resource type of a record is chosen by the depositor and is not checked, so this error flows into every search, count, and citation that relies on it: a reader looking for posters finds papers, a registry built from the metadata alone inherits thousands of non-posters, and studies of poster sharing and reuse count documents that are not posters. Because PosterSentry screens a file in under a second, repositories and aggregators could check the type when a record is deposited, audit the records they already hold, and invite depositors to correct the label, which is the kind of metadata repair that efforts such as COMET aim to coordinate.

Where the model falls short is where people struggled first. Its errors concentrate on the documents the panel decided by a single vote, while on the documents every reviewer agreed on, it is almost always right. The typology explains why: most contested documents are genuine posters at the boundary of the genre or the poster's nearest neighbors, flyers and infographics, and the model's errors fall on the same kinds of documents. The remedies differ: sharper labeling guidelines and worked examples would help the people, while the model needs more training examples of unconventional posters and of their nearest neighbors, which the adjudicated corpus now provides.

With strong engineered features, the decision boundary is close to linear, so logistic regression captures it without the cost of a deep model, and it keeps the model interpretable: each coefficient states how a feature moves the decision. The rest of the design keeps it cheap and portable: inference runs in under one second per file on a CPU, and the 20 KB head depends only on Numpy, scikit-learn, pdfplumber, pypdfium2, and Pillow. These properties matter for the stage that runs first, on everything, before the expensive language-model extraction downstream. The borderline band earns its place in this design: agreement is weakest inside it, so routing those few documents to a person removes the model's least trustworthy slice at almost no cost.

Several limitations qualify these results. First, the contested documents were adjudicated by a single senior author who was also one of the three panel reviewers. Expert arbitration is an accepted finalization procedure[21] and the review was blinded to all votes, including the adjudicator's own earlier ones, and to model output, but an adjudicator drawn from the panel brings their reading of the genre with them. The adjudicated decision often matched the adjudicator's own earlier vote (Results), and a second, independent adjudicator would let inter-adjudicator agreement be reported. Model-based label aggregation, which estimates each rater's error rates instead of trusting any single resolver, is an established alternative[29,30], and one line of annotation research argues for retaining disagreement as signal rather than resolving it at all[31]. With three raters and one contested slice, we judged expert adjudication the more transparent choice. Second, the candidate non-posters descend from a curation round whose pre-screen used structural cues including page count, so the corpus underrepresents single-page non-posters relative to deployment traffic, and corpus-level error rates may differ from survey-level rates. The joint geometry ablation shows the model is not merely recovering the pre-screen, but an unscreened benchmark is the real test. Third, the reviewers judged a single rendered page image while the model also reads full-PDF structure, so part of the disagreement may reflect the instruments rather than the judgments. Fourth, the document-type labels in the error typology come from a single curation pass with a double-labeled check, not from exhaustive dual review. Fifth, every document comes from two generalist repositories, Zenodo and Figshare, so the corpus may not represent the full range of scientific posters, such as those shared through institutional repositories, conference platforms, or disciplinary archives, and performance on posters from other sources is untested. Finally, the corpus is predominantly English, so behavior on other languages is untested, and documents whose PDFs expose no text layer give the text channel nothing to embed.

The clearest next step is an external benchmark: documents disjoint from this corpus, drawn from a wider range of sources than Zenodo and Figshare so that they better represent the full distribution of scientific posters, selected without structural pre-screening, and labeled by several reviewers per document with adjudicated disagreements. That benchmark is under way with the COMET initiative, and it will support the sub-type and format breakdowns, and the fair test on unscreened negatives, that this corpus cannot. Beyond it, the error typology points at targeted training data, layout-atypical posters and the poster's nearest neighbors above all, and repository metadata such as community membership and related identifiers could supply signals the page image cannot.

PosterSentry shows that a small, transparent model, trained on carefully built human labels, can check the type of a repository record about as reliably as a human reviewer, at negligible cost. For repositories and aggregators, PosterSentry is a practical tool for auditing and correcting poster metadata at scale, replacing time-intensive manual curation with automated screening, and a step toward the reliable, machine-actionable poster records that make posters findable, citable, and reusable.

## Data Availability

The human-validated labels, every survey vote, the adjudication decisions, the training corpus with the first-page text and the feature values the model was trained on, and the trained head are archived on Zenodo[20], and the training corpus with its feature values is also on Hugging Face[32]. The same dataset brings the labels, votes, and adjudication decisions together with document DOIs in one workbook, and lists the title, creators, DOI, and license of every source document for attribution. The archived deposit comprises the following files: survey_votes.csv (3,414 rows) records the document identifier, source repository, DOI, the three panel reviewers' independent votes, and the panel consensus; adjudication.csv (420 rows) records each contested document's panel vote pattern, blinded adjudicated decision, and timestamp; final_labels.csv (3,414 rows) gives the final human-validated label, its provenance, and training status; PosterSentry_survey_adjudication_labels.xlsx holds these three tables in one workbook with DOI links; poster_sentry_train.ndjson (3,235 rows, one JSON object per line) is the deduplicated training corpus with identifier, repository DOI, source, license, the extracted first-page text, the cleaned text the model reads, label, and label provenance; poster_sentry_features.csv (3,235 rows) holds the inputs of the final classifier for every training document, namely the 512-dimensional text embedding, the out-of-fold text score, and the 15 visual and 15 structural features; PosterSentry_CC-BY_credits.csv (also as .xlsx) lists the title, creators, year, DOI, and license of every source document; and poster_sentry_head.npz is the 20 KB trained head holding both stages' logistic regression weights and biases, both scalers' parameters, and the label mapping. Every source document carries a CC0, CC-BY, or equivalent permissive license, and the data files are released under CC-BY 4.0. The vote-level tables support reliability-aware training and evaluation beyond the single consensus label.

## Code Availability

The PosterSentry package, including the trained model head, is available on GitHub[33] and Hugging Face[34], and the training code is on GitHub. PosterSentry extracts first-page text with the layout engine of poster2json[13], which the package includes. The analysis notebook that reproduces every statistic and figure in this paper is available on GitHub[24]. PosterSentry is open source: the code and the trained model are released under the MIT license.

## Acknowledgments

We thank the Collaborative Metadata (COMET) initiative for its partnership on the forthcoming benchmark. We thank the MinishLab team for the model2vec embedding, and the maintainers of scikit-learn, pdfplumber, pypdfium2, and Pillow.

## Author Contributions

J.O.N. and B.P. conceived the study. J.O.N. designed the methodology, developed the software, validated the results, prepared the figures, and wrote the original manuscript draft.. J.O.N., D.P., N.Z., S.S., G.B., and A.B. curated the data. J.O.N., D.P., N.Z., and G.B. carried out the investigation. J.O.N. and N.Z. performed the formal analysis. J.O.N. and B.P. provided resources. B.P. supervised the work, administered the project, and acquired funding. Specifically, J.O.N. developed PosterSentry and its training pipeline and harvested and scored the repository corpus; D.P. and S.S. built the survey application and designed its web interface, making the survey usable online; and J.O.N., D.P., and N.Z. served as the survey takers, with J.O.N. as the blinded adjudicator. All authors reviewed and approved the final manuscript.

## Competing Interests

The authors declare no competing interests.

## Funding

This work was supported by The Navigation Fund through grant doi.org/10.71707/rk36-9x79.